\documentclass[%
 reprint,
 amsmath,amssymb,
 aps,
]{revtex4-2}
\usepackage[whole]{bxcjkjatype}
\usepackage{graphicx}% Include figure files
\usepackage{dcolumn}% Align table columns on decimal point
\usepackage{bm}% bold math
\usepackage{braket}
\begin{document}

\preprint{APS/123-QED}

\title{Time-resolved single-photon lock-in detection of femtosecond photon echo waveforms from InAs quantum dot ensembles}% Force line breaks with \\

\author{Yuta Kochi\textsuperscript{1,2,3}}
\email{yuta.kouchi@keio.jp}
\author{Rei Ishihara\textsuperscript{1,2}}
\author{Ryo Tamaki\textsuperscript{1,2}}
\author{Sunao Kurimura\textsuperscript{4}}
\author{Kouichi Akahane\textsuperscript{5}}
\author{Junko Ishi-Hayase\textsuperscript{1,2}}
\email{hayase@appi.keio.ac.jp}

\affiliation{1. School of Fundamental Science and Technology, Keio University, Kanagawa 223-8522, Japan}
\affiliation{2. Center for Spintronics Research Network, Keio University, Kanagawa 223-8522, Japan}
\affiliation{3. Department of Physics, Technical University of Denmark, 2800 Kongens Lyngby, Denmark}
\affiliation{4. National Institute for Materials Science, Ibaraki 305-0047, Japan}
\affiliation{5. National Institute of Information and Communications Technology, Tokyo 184-8795, Japan}

\date{\today}% It is always \today, today,

\begin{abstract}
Low-frequency fluctuations in excitation-induced backgrounds can prevent shot-noise-limited measurements of weak ultrafast optical signals. Here, we combine time-tagged single-photon lock-in processing with femtosecond up-conversion single-photon detection (UCSPD). We demonstrate the method by resolving femtosecond photon echo (PE) intensity profiles from an InAs quantum dot ensemble despite strong spontaneous emission induced by rephasing pulses. By modulating the PE-generating input pulse and digitally demodulating photon timestamps, we achieve 415 fs temporal resolution and improve the detection limit  by a factor of 11.4 at 10 s relative to photon counting with the same UCSPD without lock-in processing. The method restores near shot-noise-limited scaling with integration time and resolves otherwise obscured PE waveforms.
\end{abstract}

\maketitle

%\tableofcontents

\section{\label{sec:level1}Introduction}
Single-photon detection plays a crucial role in modern quantum optics and photonics by enabling measurements of extremely weak optical signals. At low photon fluxes, however, the signal-to-noise ratio (SNR) is often limited by background photons from stray light and spontaneous emission rather than by detector efficiency~\cite{Lau23}. Although longer integration times can improve the SNR, slow fluctuations in the excitation conditions and the material's optical response can cause variations in the background emission, preventing the expected shot-noise scaling. Moreover, when signal and background photons overlap in time, space, and spectrum, temporal gating and optical filtering alone may be insufficient to isolate the signal. These limitations are particularly challenging in ultrafast measurements, where the intrinsic sub-picosecond temporal evolution of weak optical signals must be resolved.

Lock-in detection provides an effective means of suppressing background noise and improving the SNR by selectively extracting signals at a known modulation frequency~\cite{Purz:21,Adhikari2024}. This approach has been extended to single-photon detection~\cite{Arecchi1966,Pelissier96,Braun02,Huang06,WANG12,Chen:16}, including detection after frequency conversion by Lenhard \textit{et al.}~\cite{Lenhard:12}. Jakob \textit{et al.} and Jana \textit{et al.} demonstrated time-tagged single-photon lock-in detection in coherent anti-Stokes Raman scattering (CARS) and fluorescence-detected two dimensional electronic spectroscopy of single molecules, respectively~\cite{Jakob21,Jana2025}. However, neither approach directly resolved the femtosecond temporal intensity profile of the emitted light, as direct photon timestamping is limited by the timing resolution of detectors and electronics. To overcome these timing limitations, sum-frequency generation (SFG) provides a means of achieving femtosecond temporal resolution through ultrafast optical gating. Nevertheless, combining femtosecond optical gating with time-tagged single-photon lock-in detection to reconstruct temporal intensity profiles under strong background noise has not been experimentally demonstrated, nor has its effect on the integration-time dependence of the detection limit been quantitatively investigated.

In this work, we demonstrate time-resolved single-photon lock-in detection by combining up-conversion single-photon detection (UCSPD) with digital lock-in demodulation of time-tagged photon events~\cite{Namekata2023,Kuzucu2008,Allgaier2017,Kochi24}. We apply this method to reconstruct the temporal intensity profiles of femtosecond photon echo (PE) pulses from an inhomogeneously broadened ensemble of InAs quantum dots (QDs)~\cite{Akahane02,hayase06,Hayase07,Akahane11}. In this system, spontaneous emission induced by the rephasing pulses produces a strong background that overlaps spatially and spectrally with the PE, even within the UCSPD temporal gate~\cite{Ruggiero09,Kochi2023}. To distinguish the PE from this background, we intensity-modulated the input pulse used to generate the PE and directly demodulate the photon timestamps without intermediate temporal binning. By measuring the detection limit as a function of integration time, we demonstrate that lock-in processing suppresses low-frequency background fluctuations and restores near shot-noise-limited scaling. At an integration time of 10~s, the detection limit improved by a factor of 11.4 compared with photon counting using the same UCSPD without lock-in processing. These results establish a method for resolving the temporal intensity profiles of weak optical signals emitted from materials under strong background noise, with potential applications to both coherent and incoherent optical responses through appropriate signal modulation.

\section{\label{sec:level1}Experimental Method}
\begin{figure}[t]
\centering
\includegraphics[width=\linewidth]{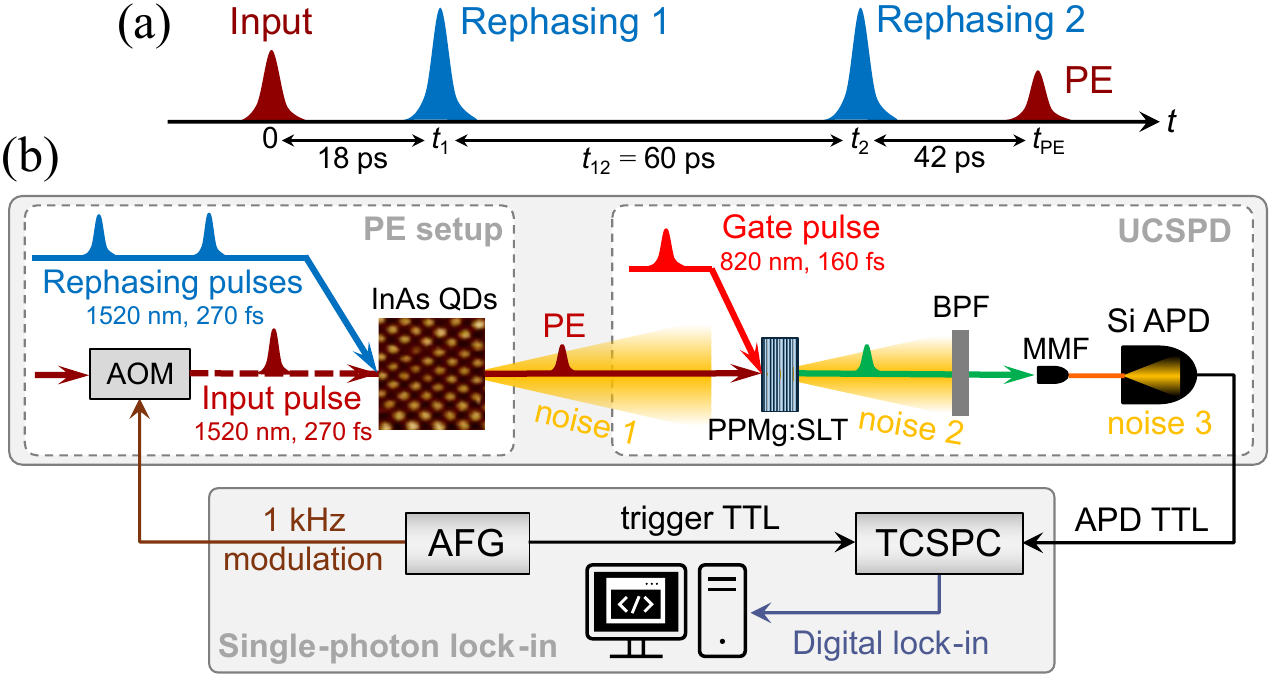}
\caption{
(a) Pulse sequence for PE generation.
(b) Detection principle. The input pulse is intensity-modulated at 1~kHz, while the rephasing pulses remain unmodulated. The detected photon stream contains PE photons and three background contributions: rephasing-induced background (noise 1), gate-induced background (noise 2), and Si APD dark counts (noise 3). The PE contribution is extracted by digital lock-in demodulation.
}
\label{fig:setup}
\end{figure}

Figure~\ref{fig:setup}(a) illustrates PE generation using the revival of silenced echo (ROSE) protocol~\cite{Damon_2011}. Taking the arrival time of the input pulse as the temporal origin, the PE emission time and wave vector are given by
\begin{eqnarray}
t_{\mathrm{PE}} &=& 2(t_2 - t_1) = 2t_{12},\\
\bm{k}_{\rm PE} &=& \bm{k}_{\rm in} + 2(\bm{k}_2 - \bm{k}_1),
\end{eqnarray}
Here, $t_1$ and $t_2$ denote the arrival times of the first and second rephasing pulses, respectively, and $t_{\mathrm{PE}}$ is the PE emission time. The interval between the rephasing pulses is $t_{12}=t_2-t_1$. The wave vectors of the input, first rephasing, second rephasing, and PE pulses are $\bm{k}_{\rm in}$, $\bm{k}_1$, $\bm{k}_2$, and $\bm{k}_{\rm PE}$, respectively. In our experiment, $t_1=18$~ps and $t_{12}=60$~ps, yielding a storage time of $t_{\mathrm{PE}}=120$~ps. The two rephasing pulses were aligned coaxially, such that $\bm{k}_1=\bm{k}_2$ and $\bm{k}_{\rm PE}=\bm{k}_{\rm in}$.

Fig.~\ref{fig:setup}(b) schematically illustrates the detection principle. The details of the optical setup are provided in Section 1.A of Supplement 1. The strain-compensated sample comprised 150 layers of self-assembled InAs QDs embedded in InGaAlAs spacers on an InP(311)B substrate. The ensemble had an inhomogeneous exciton linewidth of 7.2~THz centered at 1520~nm, supporting femtosecond PE generation under broadband resonant excitation~\cite{Kochi2023}. At 8.2~K, the sample was excited by an input pulse followed by two rephasing pulses from an optical parametric oscillator (OPO). All three pulses were centered at 1520~nm (270~fs FWHM) and linearly polarized along the $[\bar{2}33]$ crystallographic direction. Each rephasing pulse had an average power of 32~mW at the sample (the maximum available), corresponding to a pulse area of approximately $0.8\pi$. The PE was emitted near 1520~nm.

\begin{figure}[t]
\centering
\includegraphics[width=\linewidth]{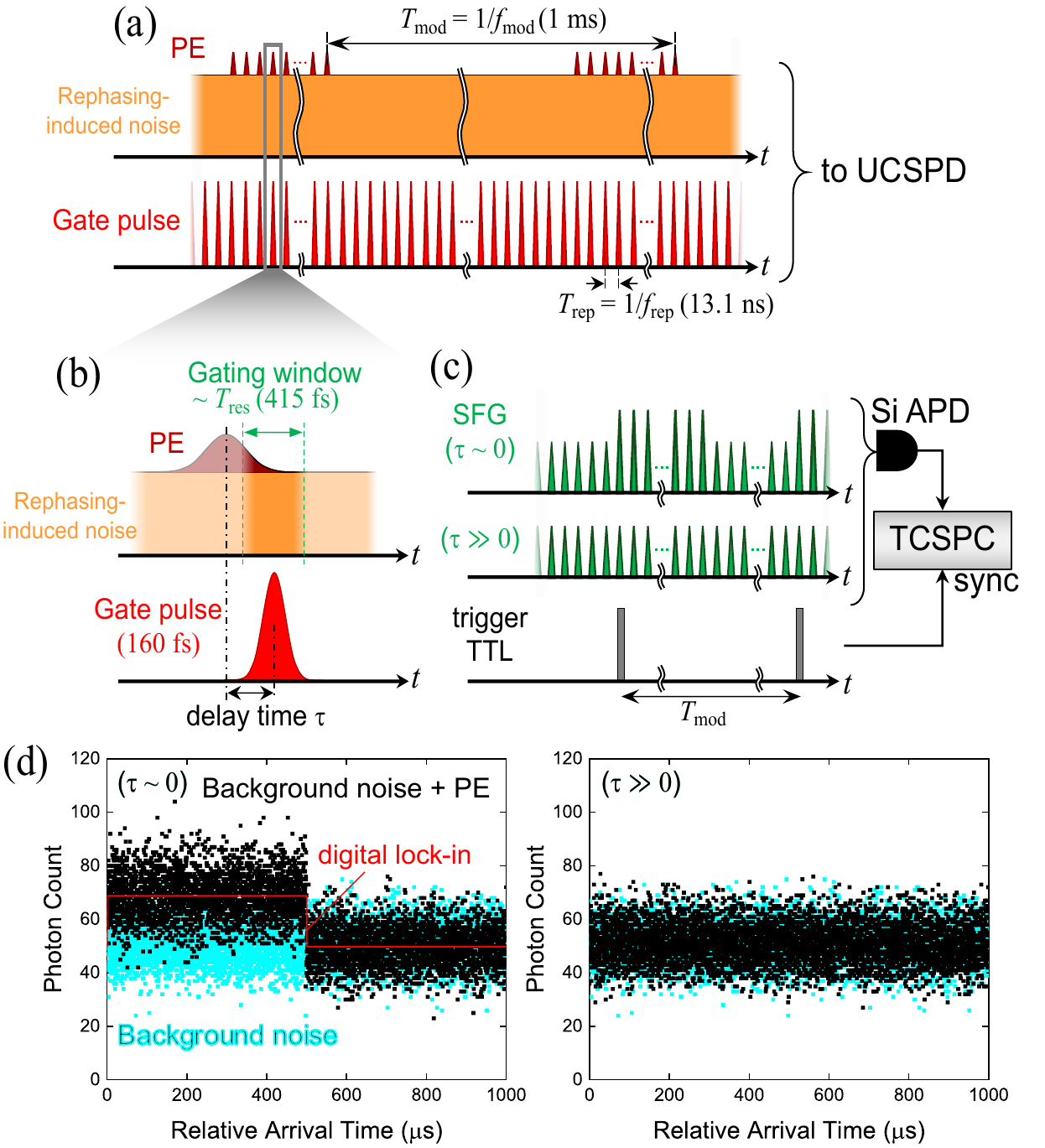}
\caption{
(a) Temporal profiles of the PE, gate pulses, and rephasing-induced background.
(b) Temporal gating of the PE and rephasing-induced background by the UCSPD.
(c) Pulse sequence after SFG. At $\tau \sim 0$, both PE photons and rephasing-induced background photons are up-converted, whereas at $\tau \gg 0$, the up-converted photons originate predominantly from the rephasing-induced background.
(d) Measured photon events folded into one modulation period ($T_{\rm mod}$). The modulated PE component is extracted directly from photon timestamps by digital lock-in demodulation. A 100 ns bin width is used for visualization only. No modulated component is observed at $\tau \gg 0$.
}
\label{fig:lockin}
\end{figure}

To resolve the femtosecond PE waveform, we employed UCSPD using gate pulses from a mode-locked Ti:sapphire laser (820~nm, 160~fs FWHM, $f_{\mathrm{rep}}=76.4$~MHz, 100~mW average power). The same laser pumped the OPO, providing synchronized excitation and gate pulses. The gate pulses and 1520 nm PE photons underwent type-0 SFG in a 2-mm-long PPMg:SLT crystal containing 1~mol.\% MgO. The crystal had a poling period of 8.62~$\mu$m and was maintained at 40~$^\circ$C. The resulting 533 nm photons were detected using a silicon avalanche photodiode (Si APD). The internal up-conversion efficiency and Si APD quantum efficiency were 5\% and 41\%, respectively. The overall detection efficiency $\eta_{\rm UCSPD}$, including optical losses, was 1.8\%. The UCSPD temporal resolution was 415~fs, determined by the gate pulse width and group-velocity mismatch between the gate and PE pulses in the crystal~\cite{Kochi24}.

The detected photon stream contained three main background contributions [Fig.~\ref{fig:setup}(b)]: rephasing-induced background dominated by spontaneous emission (noise 1), gate-induced background originating from parasitic optical processes in the nonlinear crystal (noise 2), and Si APD dark counts (noise 3). Their count rates were approximately 790 kcps, 5 kcps, and less than 100 cps, respectively. To distinguish the PE from the dominant rephasing-induced background, we intensity-modulated the input pulse at $f_{\mathrm{mod}}=1$~kHz using an acousto-optic modulator (AOM) driven by an arbitrary function generator (AFG). The modulation was a square wave with a 50\% duty cycle. The modulation frequency was chosen to reduce the influence of slow fluctuations and avoid prominent low-frequency noise peaks (see Section 2 of Supplement 1).

The input pulse modulation period ($T_{\mathrm{mod}}=1$~ms) is much longer than the laser repetition period ($T_{\mathrm{rep}}=13.1$~ns) [Fig.~\ref{fig:lockin}(a)]. The rephasing-induced spontaneous emission noise extends over a sub-nanosecond timescale, much longer than the 415~fs optical gate of the UCSPD. By scanning the delay $\tau$ between the PE and gate pulses, the SFG-based optical gate enables femtosecond-resolved sampling of the PE waveform [Fig.~\ref{fig:lockin}(b)]. Near the PE peak ($\tau\sim0$), both PE photons and the rephasing-induced background are up-converted [Fig.~\ref{fig:lockin}(c)], with the PE contribution carrying the input pulse modulation. At delays far from the PE peak ($\tau\gg0$), the detected counts are dominated by unmodulated background, including rephasing-induced emission and UCSPD-related noise.

The detected photons were recorded using a time-correlated single-photon counting module (PicoQuant MultiHarp 150N) in time-tagged time-resolved (TTTR) mode with an 80 ps timing resolution. Photon arrival times were referenced to the TTL trigger from the AFG, assigned modulation phases, and folded into one modulation period [Fig.~\ref{fig:lockin}(d)]. The 80~ps electronic timing resolution was used for 1~kHz modulation-phase assignment, whereas the 415~fs optical gate determined the PE waveform resolution. Because the PE is intensity-modulated while the dominant background remains unmodulated, digital lock-in demodulation selectively extracts the PE contribution. Repeating the measurement while scanning the delay $\tau$ reconstructs the temporal intensity profile of the PE.

Digital lock-in demodulation was performed directly on the time-tagged photon events as follows  (see Section 1.B of Supplement 1):
\begin{equation}
X = \sum_{j=1}^{N_{\rm count}}\operatorname{sgn}[\cos(\varphi_j-\phi)],
\end{equation}
Here, $N_{\rm count}$ is the total number of detected photon events during the integration time $T$, $\phi$ is the phase offset between the intensity modulation and the TTL reference, and $\varphi_j$ is the modulation phase assigned to the $j$th detected photon from its arrival time. With 50\% duty cycle square wave modulation, the contribution of an unmodulated background cancels on average, whereas the modulated PE produces a nonzero mean signal. For the 50\% duty cycle on–off modulation employed here, square wave demodulation suppresses slowly varying background fluctuations when their contributions are approximately equal in the on and off intervals. Assuming Poissonian photon statistics, the variance is given by $\mathrm{Var}(X)=\langle N_{\rm count}\rangle$, corresponding to a shot-noise-limited standard deviation of $\sigma_{\rm shot}=\sqrt{\langle N_{\rm count}\rangle}$. Thus, lock-in demodulation suppresses the mean contribution of the unmodulated background while retaining the shot noise associated with the detected photons.

\section{\label{sec:level1}Results and discussion}
\subsection{\label{sec:level2}Detection Limit}

\begin{figure}
\centering
\includegraphics[width=\linewidth]{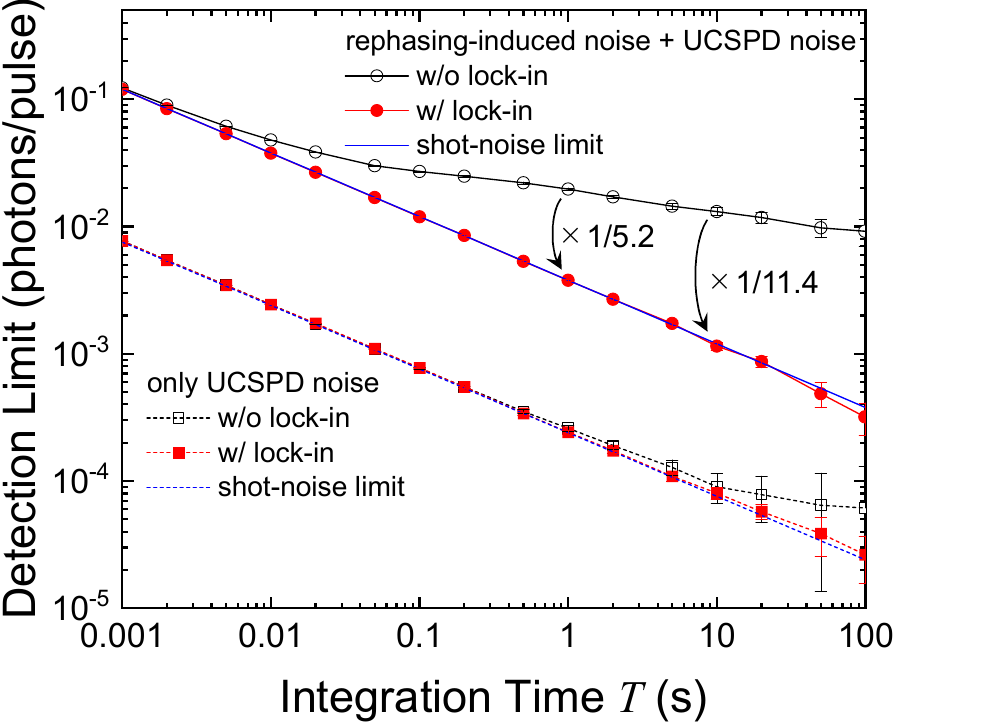}
\caption{
Detection limit $\langle n\rangle_{\rm lim}$ as a function of integration time $T$. Black open and red filled symbols represent detection limits obtained without and with single-photon lock-in processing, respectively. Squares indicate the UCSPD background alone, whereas circles indicate the combined rephasing-induced and UCSPD backgrounds.
%All measurements used the same UCSPD.
Blue solid lines show the corresponding theoretical shot-noise limits.
}
\label{fig:detectionlimit}
\end{figure}

To evaluate the performance of single-photon lock-in detection, we measured background fluctuations and defined the detection limit as the equivalent mean photon number per pulse corresponding to three times the standard deviation of the background fluctuations ($3\sigma$)~\cite{Kaiser1965,Currie1968}:
\begin{equation}
    \langle n\rangle_{\rm lim}=\frac{3\sigma}{\eta_{\rm UCSPD}(f_{\rm rep}T/2)}.
\end{equation}
The theoretical shot-noise limit was obtained by setting $\sigma=\sigma_{\rm shot}$. As shown in Fig.~\ref{fig:detectionlimit}, we recorded background counts for 1000~s with the input pulse blocked and divided the data into segments of duration $T$ to evaluate fluctuations at different integration times. The error bars indicate the statistical uncertainty due to the finite number of segments ($\frac{1000~\mathrm{s}}{T}$). For the intrinsic UCSPD noise (open squares), the fluctuations remained close to the shot-noise limit for integration times up to approximately 1~s, owing to the relatively low background count rate ($\sim$5~kcps). At longer integration times, low-frequency noise caused deviations from the expected shot-noise scaling. Lock-in processing suppressed these fluctuations, keeping the noise close to the theoretical lock-in shot-noise limit across the investigated integration time range.

When the UCSPD was connected to the PE system (circular markers), low-frequency noise increased substantially, likely due to laser-intensity and beam-pointing fluctuations and variations in the QD ensemble's optical response. Consequently, photon counting without lock-in processing (black) exhibited noise well above the shot-noise limit, deviating from the expected $1/\sqrt{T}$ scaling. In contrast, single-photon lock-in processing (red) suppressed these fluctuations, bringing the noise close to the theoretical lock-in shot-noise limit. The detection limit improved by factors of 5.2 and 11.4 at integration times of 1 and 10~s, respectively.

\begin{figure}[t]
\centering
\includegraphics[width=\linewidth]{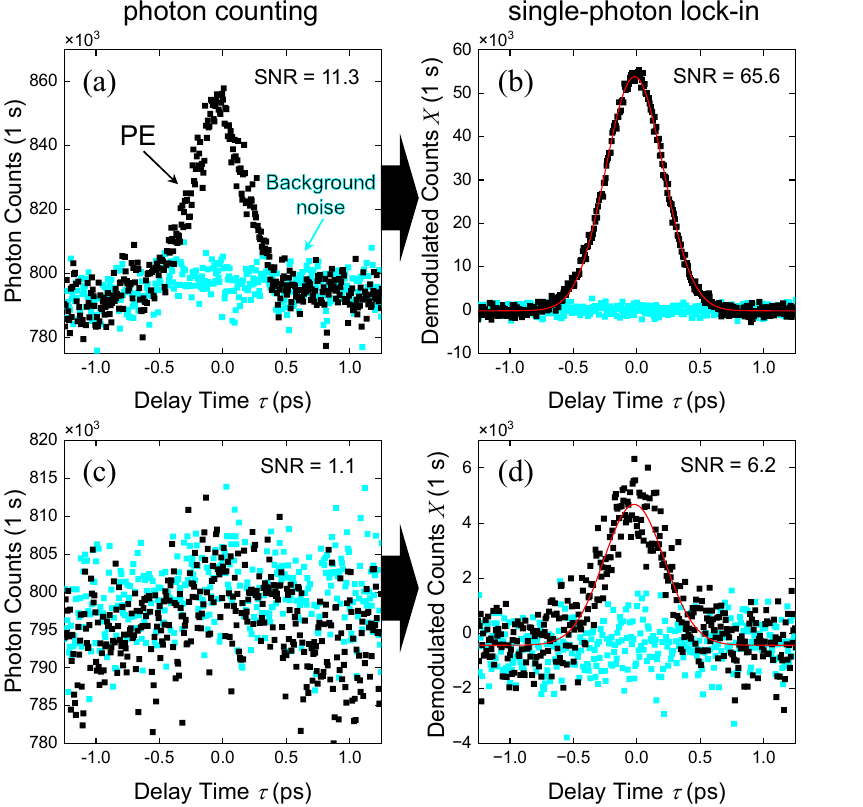}
\caption{
Comparison of PE waveforms measured using the UCSPD. Black and blue markers show measurements with the input pulse on and blocked, respectively; the two rephasing pulses and the UCSPD gate pulse remained on in both cases. Solid red curves in (b) and (d) show Gaussian fits to the PE waveforms. (a, b) PE waveforms at $\langle n_{\mathrm{PE}}\rangle=0.077\pm 0.0002$, obtained from the same UCSPD photon counting data without (a) and with (b) lock-in processing. (c, d) Corresponding waveforms at $\langle n_{\mathrm{PE}}\rangle=0.0073\pm 0.0002$ without (c) and with (d) lock-in processing.
}
\label{fig:lockin_pe}
\end{figure}

\subsection{\label{sec:level2}PE waveform measurement}
We next measured the PE waveform by scanning the UCSPD gate pulse delay $\tau$, with an integration time of $T=1$~s at each delay. The input pulse power incident on the QDs was 250 nW. Fig.~\ref{fig:lockin_pe}(a) and (b) compare PE waveforms obtained from the same UCSPD photon counting data without and with lock-in processing, respectively. The corresponding mean PE photon number was estimated to be $\langle n_{\mathrm{PE}}\rangle=0.077\pm 0.0002$ per pulse during the AOM on intervals. This value was obtained from the peak amplitude of the Gaussian-fitted lock-in waveform in Fig.~\ref{fig:lockin_pe}(b), corrected for the overall detection efficiency $\eta_{\rm UCSPD}=1.845\%$ and normalized by the number of input pulses during the AOM on intervals, $f_{\rm rep}T/2$. The PE efficiency, defined as the ratio of PE photons to incident input pulse photons, was $1.71\times10^{-4}\%$ at a storage time of 120~ps.
The SNR, defined as the PE peak amplitude divided by the standard deviation of the background noise, increased from 11.3 to 65.6, consistent with the results in Fig.~\ref{fig:detectionlimit}. The PE waveform reconstructed by lock-in processing exhibited an FWHM of 538~fs. Assuming Gaussian temporal profiles, the intrinsic PE pulse width was estimated to be 342~fs by deconvolving the 415~fs temporal response of the UCSPD. The estimated intrinsic PE width is slightly broader than the 270~fs excitation pulses, possibly reflecting the finite inhomogeneous linewidth of the QD ensemble and the reduced rephasing efficiency of QDs detuned from the excitation wavelength~\cite{kochi26}.

We further investigated the performance at a lower input pulse power of 25~nW, corresponding to $\langle n_{\mathrm{PE}}\rangle=0.0073\pm 0.0002$ per pulse. At this level, the PE waveform could not be clearly resolved without lock-in processing [Fig.~\ref{fig:lockin_pe}(c)], because the signal was below the photon counting detection limit of $\langle n\rangle_{\rm lim}=1.9\times10^{-2}$. With lock-in processing, the detection limit decreased to $\langle n\rangle_{\rm lim}=3.6\times10^{-3}$, allowing the femtosecond PE waveform to be resolved [Fig.~\ref{fig:lockin_pe}(d)].

\section{\label{sec:level1}Summary}
In conclusion, we demonstrated time-resolved single-photon lock-in detection by combining UCSPD with digital demodulation of time-tagged photon events. Applied to femtosecond PE measurements in InAs QDs, the method improved the detection limit by a factor of 11.4 at an integration time of 10~s and enabled the reconstruction of PE waveforms below the detection limit of photon counting using the same UCSPD without lock-in processing. With lock-in processing, the detection limit approached the theoretical shot-noise limit across the investigated integration-time range.
The individual recording of photon arrival times provides flexibility in digital demodulation, allowing the modulation and demodulation waveforms to be adapted to different signal characteristics and noise environments.
The combination of femtosecond optical gating and single-photon lock-in detection provides a means to resolve the temporal intensity profiles of weak optical signals under strong background noise. With suitable signal modulation, this approach may also be applicable to other coherent and incoherent optical responses. With appropriate multichannel detection and background-correlation analysis, the scheme may also support future time-resolved photon-correlation measurements.

\section*{Funding}
JSPS Grant-in-Aid for JSPS Fellows (Grant No. JP23KJ1916); JSPS KAKENHI (Grant No. JP26K22746);  JST ASPIRE (Grant No. JPMJAP2427); JST CREST (Grant No. JPMJCR24A5); the Center for Spintronics Research Network, Keio University.

\section*{Acknowledgment}
This work was supported by the Program for the Advancement of Next Generation Research Projects, Keio University. Y.K. acknowledges support from the CLUSTEC project. The QD samples were fabricated at the Advanced ICT Laboratory, NICT.

\bibliography{apssamp}% Produces the bibliography via BibTeX.

\end{document}